\documentclass[
 reprint,
 superscriptaddress,
 amsmath,amssymb,
 aps,
 prl,
nofootinbib]{revtex4-2}

\usepackage{graphicx} 
\usepackage{dcolumn}
\usepackage{bm}
\usepackage{hyperref}
\usepackage{xcolor}
\begin{document}

\author{Gaetano Lambiase}
\email{lambiase@sa.infn.it}
\affiliation{Dipartimento di Fisica ``E.R. Caianiello'' Universit\`a di Salerno, I-84084 Fisciano (Sa), Italy}
\affiliation{INFN, Gruppo collegato di Salerno, Via Giovanni Paolo II 132, Fisciano I-84084, Italy}

\author{Shinji Mukohyama}
\email{shinji.mukohyama@yukawa.kyoto-u.ac.jp}
\affiliation{Center for Gravitational Physics and Quantum Information, Yukawa Institute for Theoretical Physics,
Kyoto University, 606-8502, Kyoto, Japan}
\affiliation{Research Center for the Early Universe (RESCEU), Graduate School of Science, The University of Tokyo, Hongo 7-3-1, Bunkyo-ku, Tokyo 113-0033, Japan}
\affiliation{Kavli Institute for the Physics and Mathematics of the Universe (WPI), The University of Tokyo Institutes for Advanced Study (UTIAS), The University of Tokyo, Kashiwa, Chiba 277-8583, Japan}

\author{Tanmay Kumar Poddar}
\email{tanmay.k.poddar@durham.ac.uk}
\affiliation{INFN, Gruppo collegato di Salerno, Via Giovanni Paolo II 132, Fisciano I-84084, Italy}
\affiliation{Institute for Particle Physics Phenomenology (IPPP), Department of Physics, Durham University, Durham DH1 3LE, United Kingdom}

\author{Anna Chiara Rescigno}
\email{annarescigno@unisa.it}
\affiliation{Dipartimento di Fisica ``E.R. Caianiello'' Universit\`a di Salerno, I-84084 Fisciano (Sa), Italy}
\affiliation{INFN, Gruppo collegato di Salerno, Via Giovanni Paolo II 132, Fisciano I-84084, Italy}

\title{Exorcising ghosts with gravitational waves}

\begin{abstract}

Gravitational wave (GW) observations place stringent constraints on fourth-order gravity. In the vanishing mode-mass limit, cancellations among the massless graviton and extra massive spin-2 ghost and scalar modes prevent recovery of the general relativity quadrupole formula, in direct conflict with precision binary measurements. Using pulsar binaries and GW170817, we derive a lower bound $m> 4.6\times 10^{-12}~\mathrm{eV}$ on the massive modes in ghostful theory and also obtain mass-dependent coupling constraints on ghost-free fourth-order gravity. Our results serve the first GW test of fourth-order gravity and can be extended to alternative gravity theories.

\end{abstract}

\maketitle
\textit{Introduction.--} General Relativity (GR) has been remarkably successful in describing gravity in the infrared, accurately accounting for observations from solar system tests to gravitational wave (GW) measurements \cite{Will:2014kxa, Hulse:1974eb, LIGOScientific:2016aoc, LIGOScientific:2017zic, Kapner:2006si}. Nevertheless, as a low energy effective theory, GR is expected to receive corrections at high energies, motivating extensions involving higher curvature operators \cite{Schwarz:2000ew,Sotiriou:2010wn,Nojiri:2019dio,Starobinsky:1980te,Planck:2018jri, Hazumi:2019lys,Donoghue:1994dn,Porto:2016pyg,Cardoso:2018ptl,Sennett:2019bpc}. Among these, quadratic curvature theories provide a natural framework to probe ultraviolet modifications of gravity.

A generic feature of fourth-order gravity is the propagation of additional degrees of freedom beyond the massless spin-$2$ graviton, including a massive spin-$2$ mode that appears as an Ostrogradsky ghost \cite{Stelle:1976gc} and a massive spin-$0$ scalar. The presence of this ghost signals a violation of unitarity and has long been viewed as a fundamental theoretical inconsistency. While various proposals such as nonlocal modifications \cite{Krasnikov:1987yj,Tomboulis:1997gg,Tseytlin:1995uq,Siegel:2003vt,Biswas:2005qr,Biswas:2011ar,Biswas:2016etb,Biswas:2016egy,Buoninfante:2020ctr} or emergent Lorentz symmetry \cite{Mukohyama:2013ew,Mukohyama:2013gra,Muneyuki:2013aba,Kehayias:2014uta,Feng:2023klt,Feng:2025xsi} have been put forward to address this issue, a key question remains: beyond theoretical concerns, do ghostful theories also lead to observable inconsistencies?

In this \textit{Letter}, we show that ghostful fourth-order gravity is not only theoretically inconsistent but also observationally excluded. We demonstrate that, in the vanishing mass limit of the extra propagating modes, GW energies emitted from compact binaries exhibit a cancellation between the flux carried by the massless graviton and that of the massive spin-$2$ ghost and scalar, preventing recovery of the GR quadrupole formula. This behavior is incompatible with precision GW measurements of compact binaries.
We confront this prediction with observations, including the orbital period decay of PSR B1913+16 and PSR J1738+0333 and the chirp mass evolution of GW170817, and derive a robust lower bound on the mass of the extra modes. We further investigate whether analogous constraints can be placed on ghost-free realizations of fourth-order gravity.

The framework we consider is based on quadratic curvature gravity,
\begin{equation}
\mathcal{L}=\frac{M^2_{pl}}{2}R+\alpha_1 R^2+\alpha_2 R_{\mu\nu}R^{\mu\nu}\cdots ,
\label{frst}
\end{equation}
where $M_{pl}$ denotes the Planck mass, $\alpha_{1,2}$ are the coupling parameters, and the ellipsis denotes terms depending on torsion if present. The theory described by Eq.~\eqref{frst} in its metric (i.e. torsionless) formulation propagates a massive spin-$2$ ghost and a massive scalar, in addition to the massless graviton. Ghost-free realizations can be obtained by enlarging the geometric sector \cite{Aoki:2019snr} within a Riemann-Cartan framework with torsion, where suitable conditions on the couplings yield a healthy spectrum consisting of a massless graviton, a massive healthy spin-2 mode, and a massive scalar.

The results derived in this \textit{Letter} establish GW observations \cite{Hulse:1974eb, taylor1982new, Weisberg:1984zz, Weisberg:2016jye,Freire:2012mg,Abbott:2016xvh, LIGOScientific:2017vwq} as a direct probe of the consistency of higher curvature gravity, sharply restricting the viable parameter space of both ghostful and ghost-free theories.

\textit{Force law and radiation of propagating modes for ghostful and ghost-free gravity.--} To derive the gravitational potential, we evaluate the tree-level scattering amplitude between two conserved energy-momentum tensors mediated by the graviton propagator. In ghost-free quadratic gravity, the propagator decomposes into three modes: a massless spin-$2$ graviton (mode A), a healthy massive ($m_{2+}$) spin-$2$ tensor (mode B), and a massive ($m_{0+}$) spin-$0$ scalar (mode C), all with positive residues, ensuring unitarity and the absence of negative energy excitations. Thus, we obtain the resulting non-relativistic potential between two masses $m_1$ and $m_2$ at separation $r$ as
\begin{widetext}
\begin{equation}
V_{A}(r)+V_B(r)+V_C(r)=\frac{Gm_1m_2}{r}\Big[1+\frac{8}{3}\Big(\frac{m^2_{2+}\alpha_2}{M^2_{pl}}\Big)e^{-m_{2+}r}+\frac{4}{3}\Big(\frac{(3\alpha_1+\alpha_2)m^2_{0+}}{M^2_{pl}}\Big)e^{-m_{0+}r}\Big], 
\label{pot6}
\end{equation}
\end{widetext}
where $G=1/8\pi M^2_{ pl}$ is the gravitational constant. The massless graviton reproduces the Newtonian potential, while the massive spin-$2$ and spin-$0$ modes generate Yukawa type corrections controlled by their masses $m_{2+}$ and $m_{0+}$, which are functions of Planck mass, torsion mass and other associated coupling parameters in the theory \cite{Aoki:2019snr}. Despite being unitary, the ghost-free potential remains singular at $r=0$ if we trust the linear perturbation theory. 
By contrast, in standard (ghostful) fourth-order gravity, the potential is obtained with the substitutions $m^2_{2+}\rightarrow -M^2_{pl}/2\alpha_2$ and $m^2_{0+}\rightarrow M^2_{pl}/4(3\alpha_1+\alpha_2)$ in the prefactors of the Yukawa terms in Eq.~\eqref{pot6}. Hence, the massive spin-2 mode, being as an Ostrogradsky ghost, appears with a relative minus sign in the corresponding Yukawa term of the potential. As a result, the ghost cancels the short-distance singularity of the massless graviton, rendering the total potential finite at the origin.

We next study GW emission and the associated energy loss from quasi-stable binaries in both ghostful and ghost-free fourth-order gravity. Working in the weak-field limit, we adopt a quantum field-theoretic approach in which the binary is treated as an effective classical source coupled to radiative gravitational modes. In this framework, radiation is described by a single-vertex process \cite{Poddar:2021yjd, Mohanty:1994yi}, which reproduces the standard GR quadrupole formula \cite{Peters:1963ux} while consistently incorporating additional massive modes.

In the ghost-free theory, the total energy loss receives positive contributions from the massless spin-$2$ graviton, the massive spin-$2$ mode, and the massive spin-$0$ scalar, and smoothly reduces to GR in the limit $(\alpha_1,\alpha_2)\to 0$ independent of the masses of the extra modes. Emission of massive modes is kinematically allowed only when their masses lie below the orbital frequency $\Omega$ (or its harmonics $n\Omega$). The total energy loss rate for the ghost-free ($h$) theory is obtained as
\begin{widetext}
\begin{equation}
\frac{dE}{dt}\Bigg|_{h}=\frac{32G}{5}\mu^2a^4\Omega^6\Bigg[f(e)+
\frac{2m^2_{2+}}{M^2_{pl}}\alpha_2\sum_{n>n_{2+}}n^6\Big(1-\frac{n^2_{2+}}{n^2}\Big)^{\frac{1}{2}}\mathcal{F}_{2+}(n,e)+\frac{4m^2_{0+}}{M^2_{pl}}(3\alpha_1+\alpha_2)\sum_{n>n_{0+}} n^6\Big(1-\frac{n^2_{0+}}{n^2}\Big)^{\frac{1}{2}}\mathcal{F}_{0+}(n,e)\Bigg],
\label{dE_tot}
\end{equation}
\end{widetext}
where $n_{2+(0+)}=m_{2+(0+)}/\Omega$, $\mu$ is the reduced mass, and $a$ is the semi-major axis of the binary system. The function $f(e)$ denotes the eccentricity $(e)$ enhancement factor, while $\mathcal{F}_{2+,0+}(n,e)$ 
\footnote{$
\mathcal{F}_{2+}(n,e)=\Big[ \Big(\frac{19}{18}+\frac{11}{9}\frac{n_{2+}^2}{n^2}+\frac{2}{9}\frac{n_{2+}^4}{n^4}\Big) f(n,e)+
\frac{5}{108}\Big(1-2\frac{n_{2+}^2}{n^2}+\frac{n_{2+}^4}{n^4}\Big)\frac{J^2_n(ne)}{n^4}\Big]$ \\
$\mathcal{F}_{0+}(n,e)=\Big[\frac{1}{18}
\Big(1-\frac{2n^2_{0+}}{n^2}+\frac{n^4_{0+}}{n^4}\Big)f(n,e)+
\frac{5}{108}\Big(1+\frac{n^2_{0+}}{n^2}+\frac{1}{4}\frac{n^4_{0+}}{n^4}\Big)\frac{J^2_n(ne)}{n^4}\Big]$} 
encodes the eccentricity dependent harmonic contributions constructed from the Peters-Mathews functions $f(n,e)$ and Bessel functions $J_n(ne)$ \cite{Peters:1963ux, Poddar:2021yjd}.

In standard fourth-order gravity, however, the massive spin-$2$ mode appears as a ghost carrying negative energy. This leads to a severe phenomenological inconsistency: in the massless limit, the negative flux from the ghost cancels the combined contributions of the scalar and the massless graviton. As a result, the theory fails to reproduce the leading order GR quadrupole formula. In the non-zero limit of the massive modes, the total energy loss at the sub-leading order scales as $\Omega^4$ rather than the GR behavior $\Omega^6$. Consistency with observations, therefore, requires the ghost mass to exceed the orbital frequency. The total energy loss rate in the ghostful (g) theory is given by
\begin{widetext}
\begin{equation}
\frac{dE}{dt}\Bigg|_g\simeq \frac{32G}{5}\mu^2 a^4\Omega^4 \Bigg[ m^2_{2+}\sum_{n=1}^\infty\Big(\frac{25}{216}J^2_n(ne)-\frac{25}{36}n^4 f(n,e)\Big)+ m^2_{0+}\sum_{n=1}^\infty \Big(\frac{5}{216}J^2_n(ne)-\frac{5}{36}n^4 f(n,e)\Big)\Bigg],
\label{eq:41}
\end{equation}
\end{widetext}
which follows from Eq.~\eqref{dE_tot} upon the appropriate substitutions for $m^2_{2+,0+}$ in the prefactors of the summation terms, discussed above. The key observable is the orbital period decay rate \cite{Peters:1963ux}, determined by the total energy loss and directly testable with GW observations. In addition, deviations from the Newtonian potential modify the force law in compact binaries, altering their orbital dynamics. Consequently, the orbital decay receives contributions from both Yukawa-type corrections to the potential and radiation into massive modes in both ghost-free and ghostful theories.

We next consider coalescing binaries, whose orbits rapidly circularize under GW emission, allowing us to work in the zero eccentricity limit. For neutron stars (NSs) with radius $\sim10~\mathrm{km}$, LIGO band binaries probe Yukawa corrections from massive spin-$2$ and scalar modes with ranges $m^{-1}_i\sim\mathcal{O}(20-750)~\mathrm{km}$ ($i=2+,0+$), corresponding to $m_i\sim\mathcal{O}(10^{-11}-3\times10^{-13})~\mathrm{eV}$. These corrections are appreciable when $m_i r\lesssim 1$, while for $m_ir\gg 1$ they are exponentially suppressed. In the long range limit $m_i r\ll 1$, the Yukawa terms become degenerate with a rescaling of the Newtonian gravitational coupling in ghost-free theory.

For circular orbits, the energy loss in the ghost-free theory receives contributions from the three propagating modes as 
\begin{widetext}
\begin{equation}
\begin{aligned}
\Big(\frac{dE}{dt}\Big)_A&=\frac{32G}{5}\mu^2r^4\Omega^6,\\
\Big(\frac{dE}{dt}\Big)_B&=\frac{32G}{5}\Big(\frac{2m^2_{2+}\alpha_2}{M^2_{pl}}\Big)\mu^2 r^4 \Omega^6\sqrt{1-\frac{m^2_{2+}}{4\Omega^2}}\Big[\frac{19}{18}+\frac{11}{36}\Big(\frac{m_{2+}}{\Omega}\Big)^2+\frac{1}{72}\Big(\frac{m_{2+}}{\Omega}\Big)^4\Big]\Theta (2\Omega-m_{2+}),\\
\Big(\frac{dE}{dt}\Big)_C&=\frac{32G}{5}\Big(\frac{4m^2_{0+}(3\alpha_1+\alpha_2)}{M^2_{pl}}\Big)\mu^2 r^4\Omega^6 \frac{1}{18}\Big(1-\frac{m^2_{0+}}{4\Omega^2}\Big)^{5/2}\Theta (2\Omega-m_{0+}).
\end{aligned}
\label{kl1}
\end{equation}
\end{widetext}

Equating the radiated power to the orbital energy loss determines the evolution of the orbital frequency as
\begin{equation}
\dot{\Omega}=\dot{\Omega}_{\mathrm{GR}}\Big[1+\Delta_Y(r)\Big]\Big[1+\Delta_{\mathrm{rad}}(\Omega)\Big],
\label{rad10}    
\end{equation}
where $\dot{\Omega}_{\mathrm{GR}}=\tfrac{96}{5}(G\mathcal{M}_{ch})^{5/3}\Omega^{11/3}$ and $r=(\mathcal{M}\Omega^{-2})^{1/3}$. The correction $\Delta_Y$ arises from finite range modifications of the conservative dynamics given as 
\begin{equation}
\Delta_Y(r)=\sum_{i=2+,0+} {C_i} (\alpha_i,m_i) e^{-m_i r}(1+m_i r+ 2m^2_i r^2),    
\end{equation}
where $C_{2+}=16m^2_{2+}\alpha_2/9M^2_{pl}$ and $C_{0+}=8m^2_{0+}(3\alpha_1+\alpha_2)/9M^2_{pl}$. The correction $\Delta_{\mathrm{rad}}$ encodes radiation into the additional massive modes, given by
\begin{equation}
\begin{split}
\Delta_{\mathrm{rad}}(\Omega)=\frac{9}{8}C_{2+}C_B \Big(1-\frac{m^2_{2+}}{4\Omega^2}\Big)^{\frac{1}{2}}\Theta(2\Omega-m_{2+})+\\\frac{1}{4}C_{0+}\Big(1-\frac{m^2_{0+}}{4\Omega^2}\Big)^{\frac{5}{2}}\Theta(2\Omega-m_{0+}),
\end{split}
\end{equation}
where $\mathcal{M}=G(m_1+m_2)$, $\mathcal{M}_{\rm ch}=\tfrac{(m_1 m_2)^{3/5}}{(m_1+m_2)^{1/5}}$ is the chirp mass, and $C_B$ denotes the square-bracketed term appearing in $(dE/dt)_B$ in Eq.~\eqref{kl1}. Equation.~\eqref{rad10} captures both Yukawa corrections to the conservative dynamics and radiative losses into massive modes.

Therefore, deviations from GR are controlled by a competition between Yukawa suppression at large $m_i r$ and a sharp kinematic cutoff at $m_i=2\Omega$. In the light mass regime $m_i r\ll 1$ and $m_i\ll \Omega$, the corrections become unsuppressed and lead to the strongest constraints from GW observations, while for $m_i r\gg 1$ and $m_i> 2\Omega$, they are exponentially or kinematically suppressed, and GR is effectively recovered.

In the limit of vanishing couplings, the ghost-free theory smoothly reproduces the GR prediction $\dot{\Omega}\propto\Omega^{11/3}$. By contrast, in the limit of $m<2\Omega$ of the standard fourth-order gravity, the massive spin-$2$ mode appears as a ghost carrying negative energy, leading to a cancellation of the total energy loss, yielding $\dot{\Omega}\to 0$. As a result, $\dot{\Omega}$ at the sub-leading order scales as $\Omega^{5/3}$ at the non-zero mass limit of the modes, rendering the theory incompatible with LIGO observations.

\textit{Results.--} 
\begin{figure}
    \centering
    \includegraphics[width=1.0\linewidth]{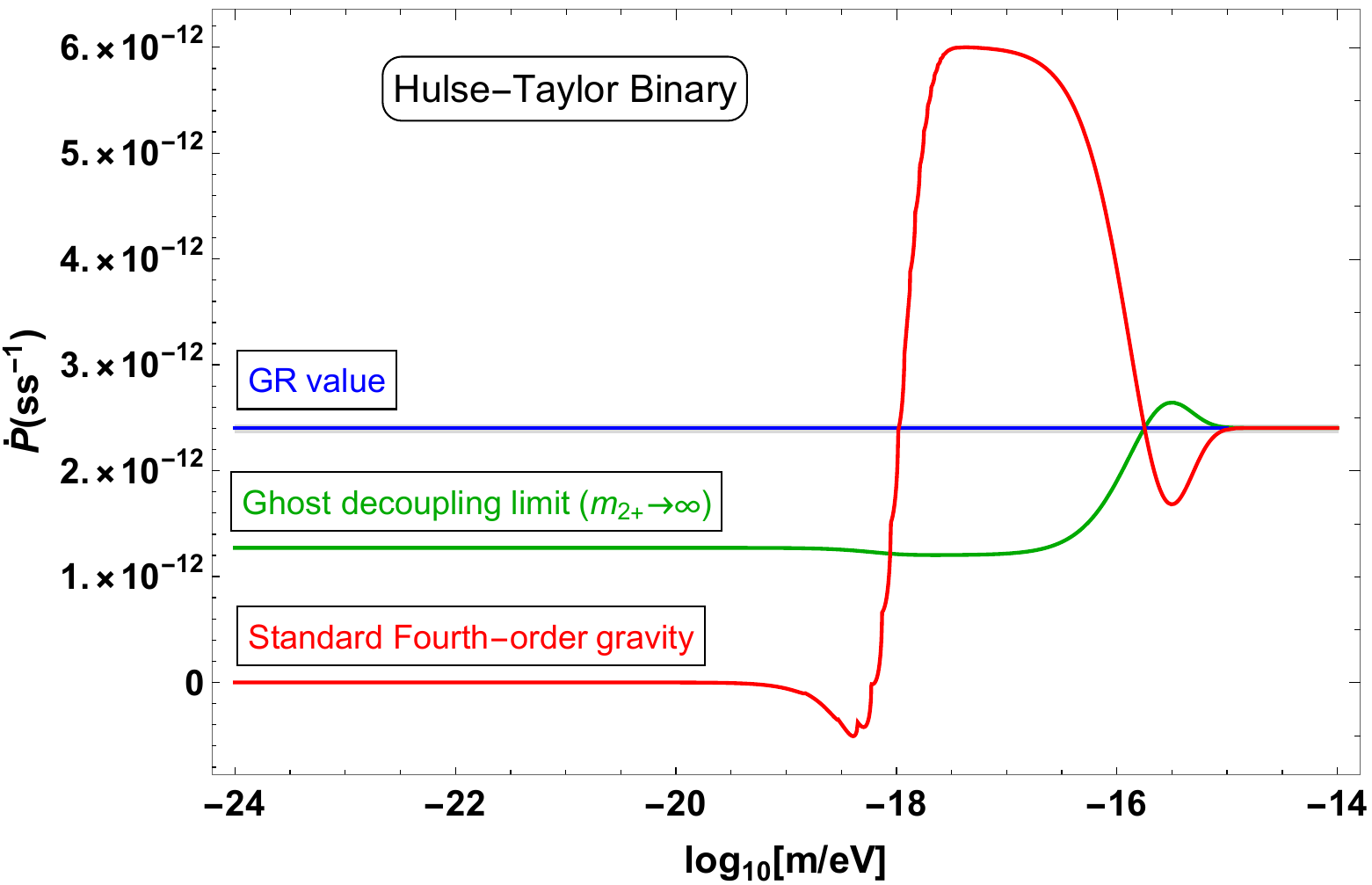}
    \caption{Orbital period decay in ghostful fourth-order gravity}
    \label{fig:qsbinary}
\end{figure}
Gravitational wave observations of quasi-stable and coalescing binaries provide stringent constraints on the masses and couplings of propagating modes in fourth-order gravity. We first confront our predictions with orbital period decay measurements of the Hulse-Taylor (HT) binary (PSR B1913+16) and the pulsar-white dwarf system PSR J1738+0333. Figure.~\ref{fig:qsbinary} compares the predicted energy loss rate in standard ghostful fourth-order gravity (red curve) with the GR expectation (blue curve). Throughout our analysis, we consider the masses of the two modes are equal. 

For small mode masses $(m\lesssim\Omega\sim 1.5\times 10^{-19}~\mathrm{eV}$ for the HT system), the orbital decay rate is strongly suppressed, approaching zero (red curve in FIG.~\ref{fig:qsbinary}). This suppression arises from a cancellation between the negative flux carried by the massive spin-2 ghost and the positive contributions from the massless graviton and massive scalar, leading to a breakdown of the GR quadrupole formula. For larger masses $(m\gtrsim \Omega)$, radiative emission is kinematically suppressed, while Yukawa corrections to the conservative force enhance the decay rate, exceeding the GR prediction by a factor $\sim 2.5$. The dip near $m\sim \Omega$ arises from the kinematic suppression of radiation at threshold, while the kink around $m\sim 1/a$ ($a\sim 1.02\times 10^{15}~\mathrm{eV}^{-1}$) reflects the onset of Yukawa suppression in the modified force law. For $m\gtrsim 1/a $ both radiative and fifth-force effects rapidly decouple, causing the theory to recover the GR limit and the red curve to merge with the GR prediction (blue curve). The green curve shows that the GR limit is not recovered even when the ghost decouples, owing to the residual scalar radiation $(m<\Omega)$ and its modification of the gravitational force law ($m<1/a$).
A similar behavior is observed for PSR J1738+0333 with different numerical values of the parameters.

For mode masses $m\gtrsim \Omega$ and $m\gtrsim 1/a$, the orbital period loss of the ghostful theory crosses the $1\sigma$ uncertainty band of observed period loss. Since the mass ranges obtained from the HT binary and PSR J1738+0333 do not overlap in the regime $m\lesssim \Omega$, no universal upper bound on the massive modes can be established in that limit. In contrast, for $m\gtrsim1/a$, the combined observations lead to a robust lower bound of $m\gtrsim 8.4\times10^{-16}~\mathrm{eV}$.

\begin{figure}
    \centering
    \includegraphics[width=1.0\linewidth]{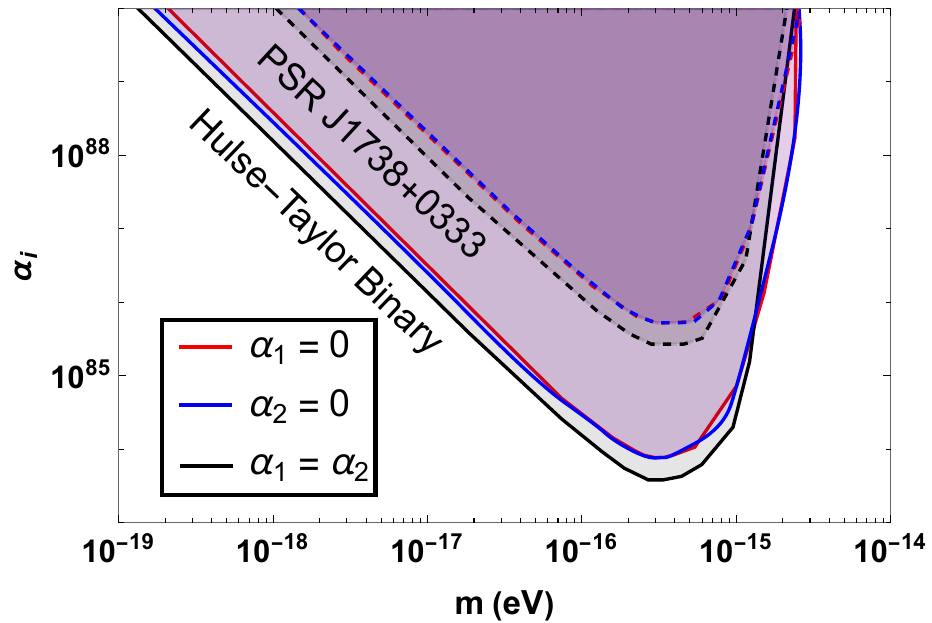}
    \caption{Constraints on couplings in ghost-free fourth-order gravity from orbital period decay}
    \label{fig:gfree binary}
\end{figure}

For the ghost-free theory, the GR limit is smoothly recovered as the couplings vanish, allowing for mass-dependent upper bounds on $\alpha_{1,2}$. Using the measured orbital decay of the HT binary and PSR J1738+0333, we derive the constraints shown in FIG.~\ref{fig:gfree binary}. The solid (dashed) curves correspond to HT (PSR J1738+0333), including both Yukawa corrections to the conservative dynamics and additional radiative channels; the HT system provides the strongest limits.

The constraints are controlled by the interplay between conservative and radiative effects. The Yukawa contribution is maximal near $m\sim 1/a$, while for $m\ll 1/a$ it becomes effectively long-range and degenerate with Newtonian gravity, weakening the bounds. For $m\gg 1/a$, the interaction becomes short-ranged and is suppressed. Radiative contributions are most significant near $m\sim\Omega$, and are suppressed for $m\gg\Omega$. In the opposite limit $m\ll\Omega$, the contribution of massive modes is also small due to the $m_{2+,0+}^2$ prefactors.

We present bounds for $\alpha_1=0$ (red), $\alpha_2=0$ (blue), and $\alpha_1=\alpha_2$ (black). The strongest constraints arise for $\alpha_1\simeq\alpha_2$, yielding $\alpha_{1,2} \lesssim 4.2\times10^{83} $ at $m\simeq 3\times10^{-16}~\mathrm{eV}$.

\begin{figure}[t]
    \centering
    \includegraphics[width=1.0\linewidth]{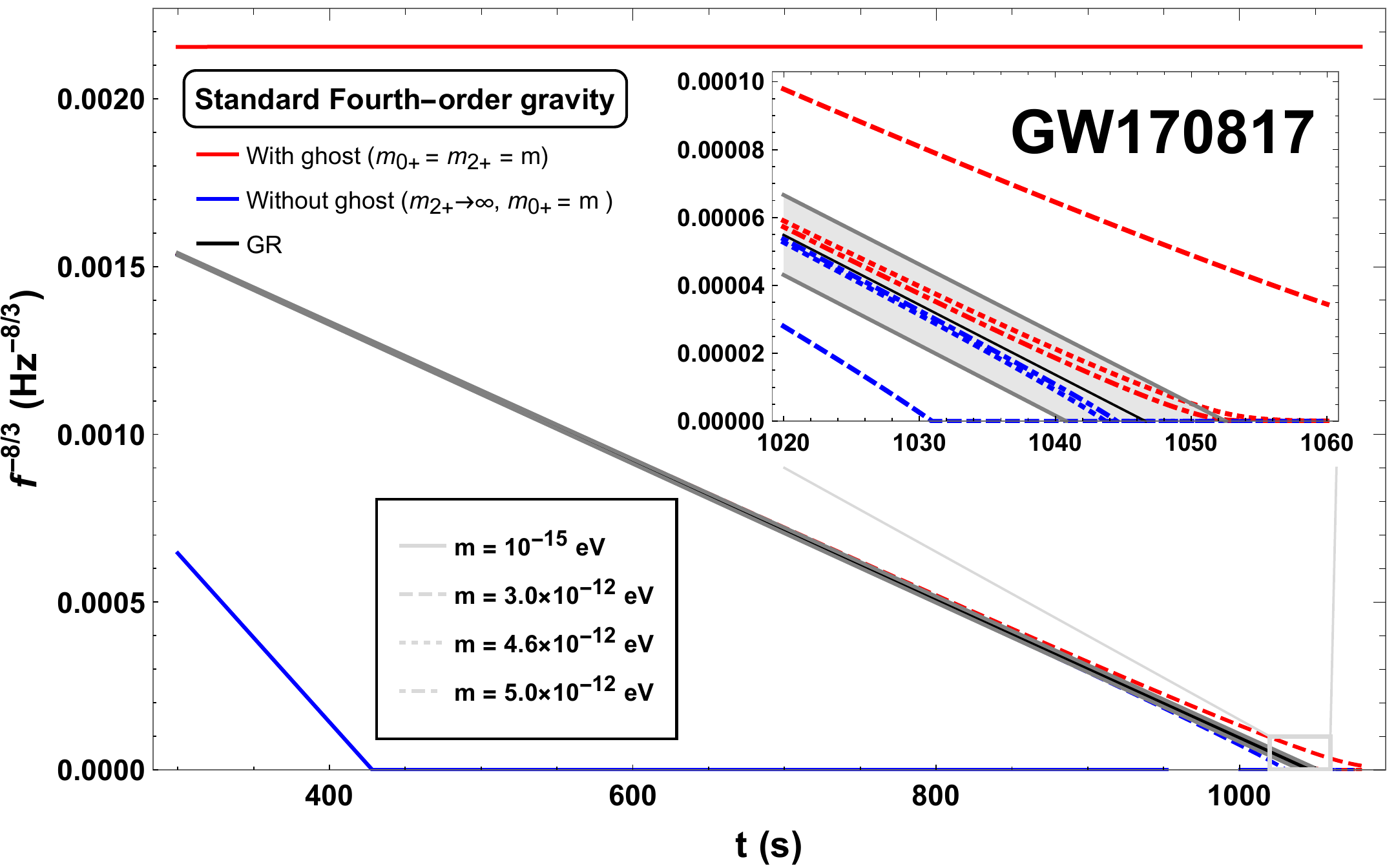}
    \caption{Constraints on the mode masses from GW170817 in standard fourth-order gravity.}
    \label{fig:coalescence}
\end{figure}

We finally consider the binary NS merger GW170817, which probes quadratic gravity at much shorter length scales ($\sim20~\mathrm{km}$) and higher frequencies ($\sim10~\mathrm{Hz}$) than quasi-stable binaries. Using the frequency chirp, we compare the predictions of ghostful and ghost-free fourth-order gravity with LIGO-Virgo observations.

Figure~\ref{fig:coalescence} illustrates the evolution of the GW frequency in the linearized variable $f^{-8/3}$ for GW170817 in presence of both fifth force and radiation effects. The GR prediction (black curve) exhibits the characteristic linear decrease, consistent with the observational uncertainty band (gray). In standard ghostful fourth-order gravity, the negative energy flux of the massive spin-$2$ ghost can cancel the contributions from the massless graviton and scalar, strongly suppressing the chirp and yielding a nearly constant GW frequency (red solid curve) for $m\lesssim 2\Omega$. For $m>2\Omega$, the GR-like Chirp behavior is recovered, however the change in $\dot{\Omega}$ formula (Eq.~\eqref{rad10}) appears due to the fifth force only. 

In contrast, the ghost-decoupling limit restores a GR-like chirp, with scalar-mediated modifications accelerating the inspiral and shifting the evolution toward higher frequencies (blue curve) for $m\lesssim 2\Omega$ and the behavior persists even for $m>2\Omega$. The deviations depend sensitively on the masses of the additional modes and diminish as these modes become heavier, approaching the GR prediction for $m> 2\Omega$, where only the fifth force contribution is active. The inset highlights deviations near coalescence, where the ghostful and ghost-free cases exhibit delayed and accelerated inspirals, respectively. Requiring consistency with the observed chirp of GW170817 yields $m>4.6\times 10^{-12}~\mathrm{eV}$ for the ghostful benchmark considered.

\begin{figure}[t]
    \centering
    \includegraphics[width=1.0\linewidth]{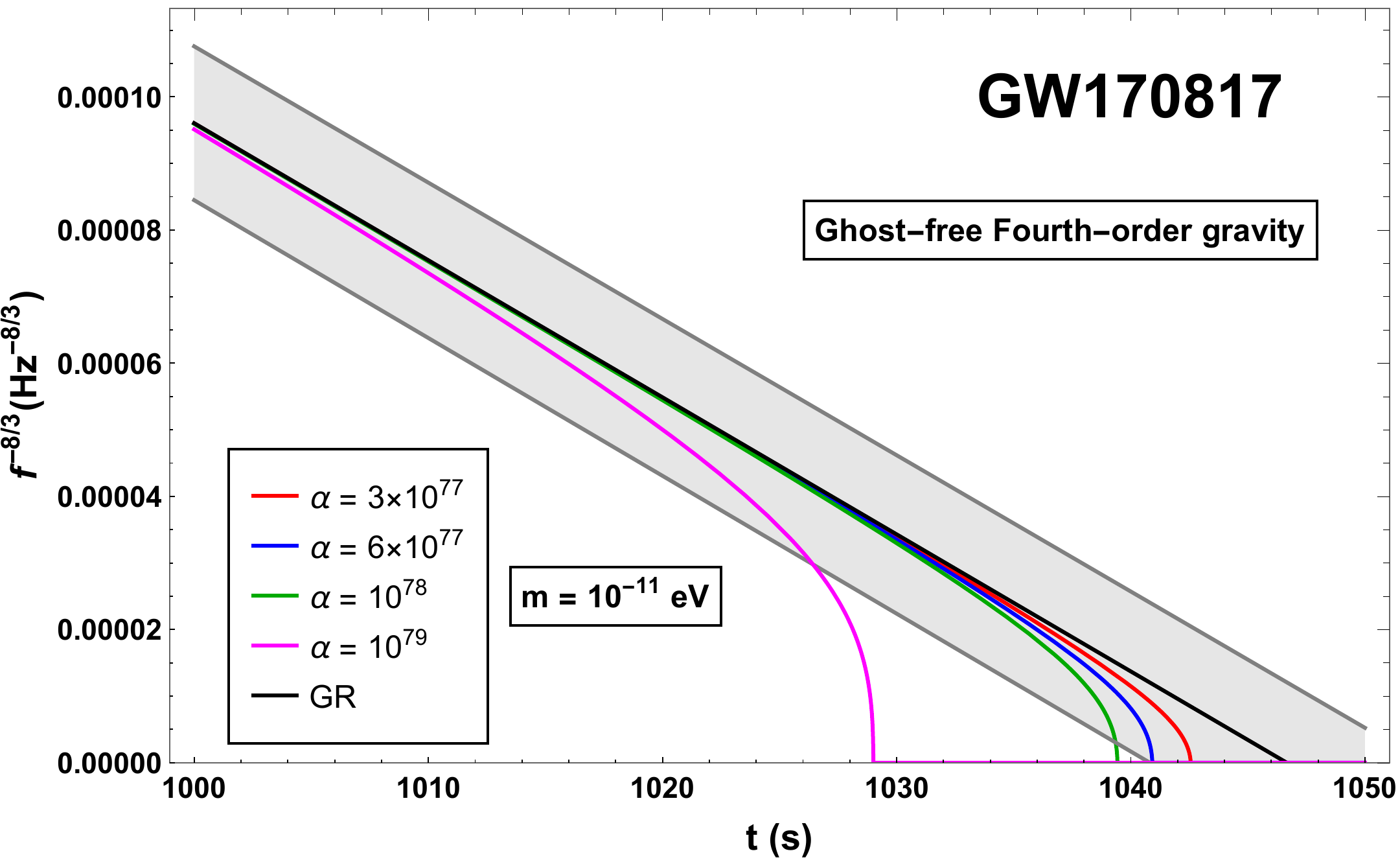}
    \caption{Constraints on the couplings from chirp mass measurements of GW170817 in ghost-free fourth-order gravity $(\alpha=\alpha_1\simeq \alpha_2)$.}
    \label{fig:chirp}
\end{figure}

In FIG.~\ref{fig:chirp}, we show that ghost-free fourth-order gravity retains the leading GR chirp scaling $\Omega^{11/3}$ of the orbital evolution, with scalar-induced corrections accelerating the inspiral. We consider both radiation and fifth force effects, where in the limit $m>2\Omega$, the fifth force contribution dominates. Requiring deviations to remain within the $0.4\%$ chirp mass uncertainty of GW170817 \cite{LIGOScientific:2017vwq} yields $\alpha<10^{78}$ for $\alpha_1\simeq\alpha_2$ at $m\simeq10^{-11}~\mathrm{eV}$. The green curve represents the limiting case, with an extrapolated coalescence time $t_c\simeq1039~\mathrm{s}$, while the magenta curve $(t_c\simeq1029~\mathrm{s})$ exhibits a larger deviation from GR $(t_c\simeq 1046.7~\mathrm{s})$. The red $(t_c\simeq 1042.6~\mathrm{s})$ and blue $(t_c\simeq 1040.9~\mathrm{s})$ curves remain within the observational uncertainty band and cannot be constrained.

\textit{Conclusions--} We have shown that standard (ghostful) fourth-order gravity is not only theoretically inconsistent due to non-unitarity, but also strongly disfavored by GW observations. In the vanishing mode-mass limit, the positive energy flux of the massless graviton is canceled by the combined contributions of the massive spin-$2$ ghost and scalar, preventing recovery of the GR quadrupole formula. As a result, the theory fails to reproduce the observed GW chirp for the mass of the modes less than the twice of the orbital frequency. Observations of the binary NS merger GW170817 event place the most stringent constraint on the ghostful theory, requiring the masses of the propagating modes to satisfy $m > 4.6\times 10^{-12}~\mathrm{eV}$.

By contrast, ghost-free quadratic curvature gravity provides a theoretically consistent and phenomenologically viable extension of GR. The theory preserves unitarity and smoothly recovers GR in the appropriate limit, while allowing mass-dependent constraints on the couplings $\alpha_1$ and $\alpha_2$. These bounds are intrinsically scale dependent: quasi-stable pulsar binaries yield $\alpha\lesssim4.2\times10^{83}$ at $m\simeq3\times10^{-16}~\mathrm{eV}$, while GW170817, probing shorter length scales, tightens the constraints to $\alpha< 10^{78}$ at $m\simeq10^{-11}~\mathrm{eV}$.

Our results demonstrate that GW observations provide a direct probe of the consistency of higher curvature gravity, linking ultraviolet modifications to infrared observables. In particular, we establish that ghost degrees of freedom in the gravitational sector are strongly constrained by data, while ghost-free theories remain viable within bounded parameter space. This work provides the first comprehensive astrophysical constraints on both ghostful and ghost-free fourth-order gravity.

Future extensions include waveform modeling for black hole, mixed, and extreme mass-ratio binaries, where post-merger/ringdown data provides sensitivity to higher mass modes \cite{LIGOScientific:2016vpg,Thompson:2020nei,Yunes:2011aa}. Quantum signatures, such as single graviton emission, remain a target for tabletop experiments \cite{Carney:2018ofe,Carney:2023nzz,Tobar:2023ksi}. Our framework also invites comparison with nonlocal gravity \cite{Calmet:2016sba,Calmet:2017rxl,Calmet:2018hfb,Calmet:2018rkj,Capozziello:2024bjb, Ewasiuk:2025uwm}, while forthcoming multi-messenger observations provide new avenues to probe ultralight modes--topics reserved for future work.

\textit{Acknowledgements.--} We are grateful to Luca Buoninfante and Kent Yagi for valuable comments on the manuscript. We are also thankful to Sumanta Chakraborty for reading the manuscript. GL acknowledges the Istituto Nazionale di Alta Matematica (INdAM), Gruppo Nazionale di Fisica Matematica. The work of SM was supported in part by Japan Society for the Promotion of Science Grants-in-Aid for Scientific Research No. 24K07017 and the World Premier International Research Center Initiative (WPI), MEXT, Japan. 

\bibliographystyle{apsrev4-1}
\bibliography{reference}
\end{document}